\documentclass[aps,pra,10pt,twocolumn,superscriptaddress,nofootinbib,longbibliography]{revtex4-2}
\usepackage{amsmath,amssymb,amsfonts,mathtools,amsthm}
\usepackage{graphicx,booktabs}
\usepackage[colorlinks=true,allcolors=blue]{hyperref}
\hypersetup{pdftitle={Frozen modes and instance-dependent lower bounds for Hamiltonian learning from Gibbs states},pdfauthor={Tohid Farajollahpour}}
\newcommand{\Tr}{\operatorname{Tr}}
\newcommand{\eps}{\varepsilon}
\newcommand{\expect}[1]{\left\langle #1 \right\rangle}
\newcommand{\lmin}{\lambda_{\min}}
\newcommand{\Kmetric}{\mathcal{K}}

\begin{document}
\title{Frozen modes and instance-dependent lower bounds for Hamiltonian learning from Gibbs states}
\author{Tohid Farajollahpour}
\email{tohid.farajollahpour@ntnu.no}
\affiliation{Department of Physics, Norwegian University of Science and Technology (NTNU), NO-7491 Trondheim, Norway}
\date{September 21, 2026}
\begin{abstract}
Hamiltonian perturbations that leave a ground state unchanged can still be distinguished through thermal excitations. For a fixed finite-dimensional Hamiltonian with a unique ground state, we characterize how these excitations resolve the covariance kernel of an identifiable candidate operator space. A cumulative spectral response form determines the largest activation threshold attainable by frozen combinations and controls the smallest Kubo-Mori and symmetric-logarithmic-derivative (SLD) information eigenvalues up to explicit polynomial factors in inverse temperature. The proof includes cancellations between frozen directions and mixing with active directions. The full linear Hamiltonian model necessarily has a frozen energy-scale direction when that scale is unknown. A restricted block can instead have positive limiting SLD information. We connect this spectral characterization to a high-probability two-point estimation bound that retains the information along the full parameter segment and requires no unbiasedness. For a frozen direction, a norm-controlled gap condition gives an explicit exponential sample lower bound at fixed nonzero error. Qubit formulas, finite spin-chain calculations, and cumulative-rank checks illustrate the distinction between a response threshold, a finite-size splitting, and a thermodynamic bulk gap. The results concern fixed systems and do not assert matching multiparameter learning rates.
\end{abstract}
\maketitle

\section{Introduction}
Hamiltonian learning from equilibrium data asks how accurately the coefficients of a local Hamiltonian can be inferred from copies of its Gibbs state. The task arises in the calibration and characterization of quantum many-body systems~\cite{bairey2019learning,gebhart2023learning,eisert2020quantum,anshu2024survey}, including quantum simulators~\cite{georgescu2014quantum,daley2022practical}. For
$H(\lambda)=\sum_a\lambda_a E_a$ and known inverse temperature $\beta$, the available state is $\rho_\beta(\lambda)=e^{-\beta H(\lambda)}/Z(\lambda)$. Its dependence on the coupling vector determines the statistical information available to any measurement.

The available data distinguish several Hamiltonian-learning problems. Previous approaches use measurement time traces~\cite{zhang2014quantum}, compressive sensing~\cite{shabani2011estimation}, quantum resources for learning and certification~\cite{wiebe2014hamiltonian}, or a single eigenstate~\cite{qi2019determining}. Controlled dynamical access also permits Heisenberg-limited scaling~\cite{huang2023learning}, while device-characterization protocols can avoid full tomography~\cite{dasilva2011practical}. Here the resource is independent copies of an equilibrium state, with no controlled evolution assumed.

The worst-case problem is well developed. Strong convexity of the log-partition function yields sample bounds for local Hamiltonian learning~\cite{anshu2021sample}. High-temperature algorithms achieve the characteristic $1/(\beta\eps)^2$ dependence, up to logarithmic factors, while worst-case low-temperature instances require exponentially many samples in $\beta$~\cite{haah2024learning}. Polynomial-time algorithms at fixed temperature and subsequent improvements address the computational problem~\cite{bakshi2024learning,narayanan2024improved,chen2025learning}. These results do not imply that every direction of every low-temperature instance has the same statistical difficulty.

Classical Ising-model learning provides algorithmic and information-theoretic precedents for this distinction~\cite{bresler2015efficiently,santhanam2012ising}. In quantum systems, learning quasi-local observables from few copies has also been studied using maximum-entropy methods and quantum optimal transport~\cite{rouze2024learning}. The tractability of thermal states is supported by complementary results on high-temperature conditional correlations~\cite{kuwahara2020clustering}, partition-function algorithms and correlation decay~\cite{harrow2020classical}, and high-temperature separability and preparation~\cite{bakshi2024hightemp}. The extension of conditional-mutual-information clustering to arbitrary temperatures~\cite{kuwahara2025clustering} further separates thermal state structure from the response of a particular coupling direction.

The relevant quantum statistical framework is also established. Garc\'ia-Pintos \emph{et al.}~\cite{garciapintos2024estimation} treat the full multiparameter SLD Fisher information, matrix Cram\'er-Rao bounds, and conditions for their simultaneous attainability. They relate precision to operator fluctuations and noncommutativity and analyze conserved quantities and qubit examples. Patel and Wilde~\cite{patelwilde2025natural} derive thermal Fisher-Bures and Kubo-Mori information matrices, compare the resulting covariance bounds, and discuss parameter estimation. The ordering of these metrics, multiparameter information geometry, and the passage to a collective parameter direction are therefore background for the present work~\cite{petz1996monotone,braunstein1994statistical}.

Our focus is the low-temperature structure of a specified operator space and its connection to a finite-sample testing bound. A direction is \emph{active} when its perturbation changes the ground-state vector to first order. It is \emph{frozen} when the ground state is an eigenvector of the perturbing operator, so its first-order statistical response arises only from excited-state populations or transitions. Commutation with the Hamiltonian is sufficient for freezing, but is not necessary. Which excited states respond depends on the operator. The first spectral excitation can be invisible to the tested direction.

Our principal result, Theorem~1, characterizes how finite-temperature
responses resolve the covariance kernel familiar from eigenstate
reconstruction~\cite{qi2019determining}. A cumulative response threshold
marks the point at which the excited-state response becomes injective on
the entire frozen subspace. This threshold determines the exponential
decay of the smallest information eigenvalue, with explicit polynomial
envelopes. The proof controls cancellations between frozen combinations
and their mixing with active directions. The full linear Hamiltonian
model always contains a frozen scale direction when overall rescaling is
admissible. Positive limiting minimum SLD information is possible for
restricted spaces with no frozen direction.

We then connect this structure to an estimation task. For an admissible
segment $\lambda+tv$, $0\le t\le2\eps$, with $\|v\|_2=1$, define
\begin{equation}
 \bar F_{v,2\eps}=\max_{0\le t\le2\eps}
 v^\top F^{\mathrm{SLD}}(\lambda+tv)v.
 \label{eq-intro-segment}
\end{equation}
An estimator that recovers $v^\top\lambda$ to error strictly below $\eps$ with probability at least $2/3$ at both endpoints requires
\begin{equation}
 N\ge\frac{1}{9\eps^2\bar F_{v,2\eps}}.
 \label{eq-op-bound}
\end{equation}
Theorem~2 proves this finite-sample statement without an unbiasedness assumption. If $v$ is supported on terms in a bounded region $R$, only the corresponding principal block of the \emph{global-state} Fisher matrix enters. This support condition does not restrict measurements to $R$. For fixed $\beta$, fixed finite system size, and $\eps\to0$, the segment information approaches $v^\top F^{\mathrm{SLD}}(\lambda)v$. Choosing a minimal eigenvector then gives the familiar pointwise inverse-eigenvalue scale in that local limit. At finite error the segment dependence must be retained.

For a frozen perturbation, Corollary~2 gives an explicit way to control
this whole segment. If its maximum operator-norm shift is below its
response gap, the responding sector stays thermally suppressed throughout
the segment. This yields an exponential lower bound at fixed nonzero
error, with a conservatively reduced activation exponent.

The Kubo-Mori covariance
\begin{equation}
 \Kmetric_{ab}=\int_0^1\Tr\!\left[
 \rho_\beta^s\delta E_a\rho_\beta^{1-s}\delta E_b\right]ds,
 \quad \delta E_a=E_a-\expect{E_a},
 \label{eq-kubo-mori}
\end{equation}
provides a complementary susceptibility interpretation. Its information matrix $\beta^2\Kmetric$ is the Hessian of $\log Z$ and dominates the SLD information. The relative-entropy counterpart of Eq.~\eqref{eq-op-bound} is
\begin{equation}
 N\ge\frac{1}{9\beta^2\eps^2\bar\mu_{v,2\eps}},\quad
 \bar\mu_{v,2\eps}=\max_{0\le t\le2\eps}v^\top\Kmetric(\lambda+tv)v.
 \label{eq-main-bound}
\end{equation}
For an active direction at fixed finite size, $\Kmetric[O,O]\sim\chi_0(O)/\beta$ while the SLD information tends to a positive constant. Thus the pointwise inverse free-energy curvature falls as $1/\beta$, whereas the inverse SLD information saturates. A lower bound based on the former does not establish an achievable improvement from cooling.

The two-point method and the ordering of information metrics are standard. The central contribution is the cumulative excited-state resolution of the frozen kernel, including control of the smallest eigenvalue and its connection to a finite-error estimation bound. The numerical examples separate this response threshold from the first level splitting. Our proofs take the low-temperature limit at fixed Hamiltonian and operator space. A thermodynamic statement would require further estimates uniform in volume and control of the order of limits. We neither derive such estimates nor infer an achievable multiparameter sample complexity from the lower bound.

\section{Preliminaries}\label{sec-prelim}
We consider a finite lattice of $n$ qudits with a local Hamiltonian
\begin{equation}
 H(\lambda)=\sum_{a=1}^m\lambda_a E_a,
 \qquad \rho_\beta(\lambda)=\frac{e^{-\beta H(\lambda)}}{Z(\lambda)}.
 \label{eq-ham}
\end{equation}
The elementary terms have bounded support and operator norm, and the couplings belong to a specified bounded admissible set. A fixed bound on coupling magnitudes can be absorbed into the energy units. It need not equal one in a numerical example. The inverse temperature is known and positive. The estimation task is to recover the coefficients to a specified accuracy from $N$ independent copies, allowing arbitrary collective measurements unless otherwise stated.

Identity components and linear dependencies are removed from the parameter space. We fix its normalization. For a Pauli dictionary we use $\Tr(E_aE_b)/d=\delta_{ab}$, with $d$ the Hilbert-space dimension. A unit coefficient vector $v$ determines $O_v=\sum_a v_aE_a$ with normalized Hilbert-Schmidt norm one. This does not imply $\|O_v\|_{\mathrm{op}}=1$. A collective direction is distinct from an elementary dictionary term. For other identifiable candidate spaces one fixes an inner product and an orthonormal basis before discussing eigenvalues.

Writing $f(\lambda)=\log Z(\lambda)$ gives
\begin{equation}
 \partial_a f=-\beta\expect{E_a},\qquad
 \partial_a\partial_b f=\beta^2\Kmetric_{ab}.
 \label{eq-grad-hess}
\end{equation}
For finite $\beta$ the state is full rank. The SLDs $L_a$ are defined by $\partial_a\rho=(\rho L_a+L_a\rho)/2$, and
\begin{equation}
 F^{\mathrm{SLD}}_{ab}=\tfrac12\Tr\rho(L_aL_b+L_bL_a).
 \label{eq-sld-definition}
\end{equation}
Both matrices are real positive definite on the identifiable parameter space. The SLD information is four times the Bures metric~\cite{braunstein1994statistical,hubner1992computation}. The matrix $\beta^2\Kmetric$ is the Bogoliubov-Kubo-Mori information~\cite{petz1996monotone,sbahi2022provably,patelwilde2025natural}.
The underlying mixed-state fidelity is the Uhlmann-Jozsa fidelity~\cite{uhlmann1976transition,jozsa1994fidelity}. Reviews of quantum estimation and metrology discuss the statistical meaning of these local information measures~\cite{paris2009quantum,toth2014quantum,liu2020quantum}.

\section{Local directions and moment matching}\label{sec-master}
For a region $R$, let $V_R$ be the real span of candidate terms supported in $R$. Define $\Kmetric_R$ and $F^{\mathrm{SLD}}_R$ as the associated principal blocks of the information matrices of the full Gibbs state. For a coefficient vector supported in $R$,
\begin{equation}
 v^\top\Kmetric v=v^\top\Kmetric_Rv,\qquad
 v^\top F^{\mathrm{SLD}}v=v^\top F^{\mathrm{SLD}}_Rv.
 \label{eq-local-block}
\end{equation}
The bound for this perturbation is therefore a lower bound for a learner that must succeed on the full admissible model. No clustering assumption is needed for this restriction of parameters. These blocks are not, in general, the information matrices of the reduced state on $R$, and their definition does not assert that an optimal measurement is spatially local. Nor does a lower bound on one principal block determine the smallest eigenvalue of the full matrix. Such comparisons require additional spectral hypotheses.

The Kubo-Mori covariance is also the Jacobian of the moment map, but is not in general the covariance of measured outcomes. This distinction already matters for one known direction.

\emph{Lemma 1} (Local moment-matching variance).
In the one-parameter family $H(\theta)=H+\theta O$, measure $O$ separately on each copy and invert its mean locally. At an interior regular point, the resulting estimator has the asymptotic variance
\begin{equation}
 \operatorname{Var}(\hat\theta)=
 \frac{\operatorname{Var}_{\rho}(O)}{N\beta^2\Kmetric[O,O]^2}+o(N^{-1}).
 \label{eq-moment-cost}
\end{equation}
Here the inverse is taken on its regular branch, with a bounded continuation if the empirical mean lies outside that branch.

\noindent\emph{Proof.}
The sample mean has variance $\operatorname{Var}_{\rho}(O)/N$ and the derivative of the mean is $-\beta\Kmetric[O,O]$. The delta method gives Eq.~\eqref{eq-moment-cost}. A bounded continuation outside a neighborhood of the true mean does not affect the leading variance, since $O$ is bounded and those deviations have exponentially small probability.\hfill$\square$

Replacing the numerator by $\Kmetric[O,O]$ is justified for a commuting direction, but not generally. For an active gapped qubit, $\operatorname{Var}_{\rho}(O)$ remains of order one while $\Kmetric[O,O]\sim1/\beta$. Equation~\eqref{eq-moment-cost} then has a temperature-independent leading coefficient. This observation concerns this particular estimator and does not prove multiparameter attainability.

\section{SLD information and free-energy curvature}\label{sec-algorithm}
We recall the known comparison of the two thermal information matrices~\cite{garciapintos2024estimation,patelwilde2025natural} and state the single-parameter Cram\'er-Rao bound separately from the finite-sample testing result.

\emph{Lemma 2} (Thermal information weights).
Let $H|i\rangle=E_i|i\rangle$, $p_i=e^{-\beta E_i}/Z$, and $\delta O=O-\expect{O}$. Then
\begin{equation}
\begin{aligned}
 \beta^2\Kmetric[O,O]&=\sum_{ij}w^{\mathrm{KM}}_{ij}|(\delta O)_{ij}|^2,\\
 F^{\mathrm{SLD}}[O,O]&=\sum_{ij}w^{\mathrm{SLD}}_{ij}|(\delta O)_{ij}|^2,
\end{aligned}
\label{eq-weights}
\end{equation}
where, for unequal populations,
\begin{equation}
\begin{aligned}
 w^{\mathrm{KM}}_{ij}&=\beta^2\frac{p_i-p_j}{\ln p_i-\ln p_j},\\
 w^{\mathrm{SLD}}_{ij}&=\frac{2\beta^2(p_i-p_j)^2}{(p_i+p_j)(\ln p_i-\ln p_j)^2},\\
 \frac{w^{\mathrm{KM}}_{ij}}{w^{\mathrm{SLD}}_{ij}}
 &=x_{ij}\coth x_{ij},\qquad x_{ij}=\frac{\beta|E_i-E_j|}{2}.
\end{aligned}
\label{eq-weight-ratio}
\end{equation}
At equal energies both weights are $\beta^2p_i$. Hence $F^{\mathrm{SLD}}\preceq\beta^2\Kmetric$, with equality on commuting directions. The energy difference in the ratio is a transition energy. It is not generally the activation energy of the lower state in that transition.

\noindent\emph{Proof.}
The integral in Eq.~\eqref{eq-kubo-mori} gives the logarithmic mean $\ell_{ij}=(p_i-p_j)/(\ln p_i-\ln p_j)$, continued to $p_i$ at equality. Differentiating the Gibbs state along $H+\theta O$ gives $(\partial_\theta\rho)_{ij}=-\beta\ell_{ij}(\delta O)_{ij}$. Substitution into $F^{\mathrm{SLD}}=\sum_{ij}2|\partial_\theta\rho_{ij}|^2/(p_i+p_j)$ yields the weights and their ratio. The ratio is at least one and tends to one as the transition energy tends to zero.\hfill$\square$

\emph{Proposition 1} (Single-parameter covariance bound).
With all other couplings known, any locally unbiased estimator of $\lambda_a$ satisfies
\begin{equation}
 \operatorname{Var}(\hat\lambda_a)\ge\frac{1}{NF^{\mathrm{SLD}}_{aa}},
 \qquad F^{\mathrm{SLD}}_{aa}\le\beta^2\Kmetric_{aa}.
 \label{eq-thm-samples}
\end{equation}
This is the standard quantum Cram\'er-Rao inequality~\cite{helstrom1976quantum,holevo1982probabilistic,braunstein1994statistical,garciapintos2024estimation}. The second inequality is Lemma~2. The covariance inequality is valid at finite $N$ under its unbiasedness condition. Attainability by adaptive one-parameter procedures is an asymptotic statement under regularity conditions~\cite{fujiwara2006adaptive,gill2000state}.\hfill$\square$

For several unknown couplings the corresponding covariance bound involves the inverse of the full SLD matrix, and simultaneous attainability is a separate compatibility question~\cite{garciapintos2024estimation,albarelli2020perspective}. We do not equate the directional quantities plotted below with a proven multiparameter finite-error sample complexity.

For a fixed finite Hamiltonian with a unique ground state, let $\Delta_j=E_j-E_0>0$. The ground-to-excited terms in Lemma~2 give
\begin{align}
 F^{\mathrm{SLD}}[O,O]&\longrightarrow
 J_0(O)=4\sum_{j>0}\frac{|O_{0j}|^2}{\Delta_j^2},\nonumber\\
 \Kmetric[O,O]&=\frac{\chi_0(O)}{\beta}+O(e^{-\beta\Delta}),\nonumber\\
 \chi_0(O)&=2\sum_{j>0}\frac{|O_{0j}|^2}{\Delta_j},
 \label{eq-sld-limit}
\end{align}
where $\Delta=E_1-E_0$ and constants depend on the fixed system. Active directions have $J_0(O)>0$. Their inverse SLD information approaches a constant, although their inverse free-energy curvature scales as $1/\beta$. The next section establishes the corresponding statement for a whole operator space and determines the exponential scale when frozen directions occur.

The quantity $J_0(O)/4$ is the ground-state fidelity susceptibility for the perturbation $O$, connecting this limit with the geometric study of ground-state response and quantum phase transitions~\cite{zanardi2006ground,gu2010fidelity}. That connection does not supply a system-size-independent bound near a critical point.

\section{Physical characterization of the local response}\label{sec-lambda}

The lower bounds below depend on the response of a tested coupling direction.
We first characterize the pointwise metrics at a fixed Hamiltonian. Transferring
this characterization to a finite estimation interval requires the segment
control stated in Section~\ref{sec-lower}.

\textit{Susceptibility and normalization.}
Fix a finite system and let $V_R$ be the real span of the candidate terms
supported in $R$, with the normalized Hilbert-Schmidt inner product of
Section~\ref{sec-prelim}. Identity directions are excluded. Thus the eigenvalues
of a metric on $V_R$ are extrema over coefficient vectors of Euclidean norm one.
The Kubo formula gives
\begin{equation}
  \Kmetric_\beta[O,O]=\frac{\chi_O}{\beta},\qquad
  \chi_O=\int_0^\beta\expect{\delta O(\tau)\delta O}_{\rho_\beta}\,d\tau,
  \label{eq-suscept}
\end{equation}
where $O(\tau)=e^{\tau H}Oe^{-\tau H}$ and
$\delta O=O-\expect{O}_{\rho_\beta}I$~\cite{kubo1957statistical}.
At high temperature the metric tends to the infinite-temperature covariance,
which is positive definite on an identifiable candidate space. At low
temperature its behavior depends on the direction.

\textit{Three distinct gaps.}
For a finite system with a unique ground state, write
$\Delta=E_1-E_0>0$ for the finite-size spectral gap. In a sequence of systems this
can be a splitting within a quasi-degenerate ground-state manifold, tending to
zero with size. It need not equal the thermodynamic bulk gap above the
\emph{complete} ground-state manifold. A third quantity is the response gap of
an operator, defined below. Its lowest thermally occupied response channel may
lie above either of these scales. The theorem in this section concerns the
finite system with a unique ground state. It does not identify its spectral gap
with a bulk gap, or cover a degenerate ground space by selecting one vector
from that space.

\textit{Active and frozen subspaces.}
For a unique ground state $|0\rangle$, define
\begin{equation}
  \mathcal F_R=\{O\in V_R\mid O|0\rangle=O_{00}|0\rangle\},
  \qquad \mathcal A_R=\mathcal F_R^\perp.
  \label{eq-frozen-subspace}
\end{equation}
A frozen direction has no ground-to-excited matrix elements. Every conserved
direction is frozen, but a frozen direction can act noncommutatively within the
excited sector. The positive forms
\begin{equation}
 \chi_0(O)=2\sum_{j>0}\frac{|O_{0j}|^2}{E_j-E_0},\qquad
 J_0(O)=4\sum_{j>0}\frac{|O_{0j}|^2}{(E_j-E_0)^2}
 \label{eq-ground-response-forms}
\end{equation}
have common kernel $\mathcal F_R$ and are positive definite on
$\mathcal A_R$ when that subspace is nonzero. Directions outside
$\mathcal F_R$, including mixtures of active and frozen components, have a
nonzero ground-state response.

The ground-state covariance matrix of the candidate operators is
\begin{equation}
 C^{(0)}_{ab}=\tfrac12\langle0|\{\delta_0E_a,\delta_0E_b\}|0\rangle,
 \qquad \delta_0E_a=E_a-\langle E_a\rangle_0I.
 \label{eq-ground-covariance}
\end{equation}
It obeys
\begin{equation}
 v^\top C^{(0)}v=\|(O_v-\langle O_v\rangle_0I)|0\rangle\|^2,
 \label{eq-covariance-kernel}
\end{equation}
so $\mathcal F_R$ is exactly its kernel on the candidate space.
Qi and Ranard~\cite{qi2019determining} use this covariance kernel to
characterize Hamiltonians sharing an eigenstate, including their overall
scale ambiguity. Here the question is how excited-state responses resolve
that zero-temperature kernel and determine the least thermal information.

For the full linear model at an interior point $\lambda\ne0$, an admissible
variation of the overall energy scale supplies the frozen direction
\begin{equation}
 v=\lambda/\|\lambda\|_2,\qquad O_v=H/\|\lambda\|_2.
 \label{eq-frozen-scale}
\end{equation}
A positive rescaling of $H$ preserves its ground-state vector. Thus the
active-only case below applies to restricted candidate spaces or models
with a fixed overall scale, and cannot describe unrestricted estimation
of every coefficient with unknown scale. Fixing the scale removes this
particular ambiguity but need not remove other frozen directions. A local
block can be active-only even though the full model contains the scale
direction.

To define the frozen response gap without choosing a basis inside degenerate
excited eigenspaces, set $B_O=O-O_{00}I$, and let $P_e$ project onto the
eigenspace at excitation energy $e=E-E_0>0$. For nonzero $O\in\mathcal F_R$,
\begin{equation}
 \Delta_O^{\mathrm{exc}}=\min\{e>0\mid P_e B_O\ne0\}.
 \label{eq-response-gap}
\end{equation}
This detects diagonal contrasts with $O_{00}$, transitions inside an excited
eigenspace, and transitions between distinct excited energies. For the latter,
the activation energy is the lower participating excitation energy, whereas
the transition gap in Lemma~2 is their energy difference.

If $\mathcal F_R\ne\{0\}$, define the cumulative response form
\begin{equation}
 Q_e(O)=\|P_{(0,e]}B_O\|_{\mathrm{HS}}^2,
 \qquad P_{(0,e]}=\sum_{0<e'\le e}P_{e'},
 \label{eq-cumulative-response}
\end{equation}
on $\mathcal F_R$, and set
\begin{align}
 \Delta_\star
 &=\min\{e\mid Q_e\text{ is positive definite on }\mathcal F_R\}\notag\\
 &=\max_{\substack{O\in\mathcal F_R\\\|O\|=1}}
       \Delta_O^{\mathrm{exc}}.
 \label{eq-deltastar}
\end{align}
These extrema exist because, at the highest excitation energy, $Q_e(O)=0$ would force
$B_O=0$, contrary to identifiability for nonzero $O$. At the first threshold
where $Q_e$ is positive definite, its preceding kernel supplies a direction
whose response first appears at that threshold. In particular,
$\min_{\|O\|=1,O\in\mathcal F_R}Q_{\Delta_\star}(O)>0$.
This common lower bound concerns one cumulative form, not each direction's
leading coefficient at its own response gap.

\emph{Theorem 1} (Response of a fixed finite system).
Fix $H$ with a unique ground state and finite gap $\Delta>0$, and a nonzero
identifiable candidate space $V_R$. Constants and the threshold $\beta_0$ in
the following statements may depend on $H$ and $V_R$, but not on $\beta$.
For a fixed direction with $\chi_0(O)>0$,
\begin{align}
 \Kmetric_\beta[O,O]&=\chi_0(O)/\beta+O(e^{-\beta\Delta}),\notag\\
 F^{\mathrm{SLD}}_\beta[O,O]&=J_0(O)+O(\beta^2e^{-\beta\Delta}).
 \label{eq-lambda-scaling}
\end{align}
For every fixed nonzero frozen $O$, there are positive direction-dependent
constants such that, for $\beta\ge\beta_0$,
\begin{align}
 c_O\beta^{-1}e^{-\beta\Delta_O^{\mathrm{exc}}}
 &\le\Kmetric_\beta[O,O]\le C_Oe^{-\beta\Delta_O^{\mathrm{exc}}},\notag\\
 c'_Oe^{-\beta\Delta_O^{\mathrm{exc}}}
 &\le F^{\mathrm{SLD}}_\beta[O,O]
       \le C'_O\beta^2e^{-\beta\Delta_O^{\mathrm{exc}}}.
 \label{eq-frozen-direction-envelopes}
\end{align}
For the full region matrices, if $\mathcal F_R=\{0\}$ then
\begin{equation}
 \lmin(\Kmetric_R)=\Theta(\beta^{-1}),\qquad
 \lmin(F^{\mathrm{SLD}}_R)=\Theta(1).
 \label{eq-active-block-scaling}
\end{equation}
If $\mathcal F_R\ne\{0\}$, whether or not active directions coexist,
\begin{equation}
 c\beta^{-1}e^{-\beta\Delta_\star}
 \le\lmin(\Kmetric_R)\le Ce^{-\beta\Delta_\star},
 \label{eq-mu-scaling}
\end{equation}
\begin{equation}
 c'e^{-\beta\Delta_\star}
 \le\lmin(F^{\mathrm{SLD}}_R)\le C'\beta^2e^{-\beta\Delta_\star}.
 \label{eq-fsld-block}
\end{equation}
Thus a frozen subspace determines the smallest exponential scale. Its scale
is not added to that of the active block.

\noindent\emph{Proof.}
Shift $E_0$ to zero and write $p_i=e^{-\beta E_i}/Z$.
The ground-to-excited pairs in the Lehmann sums converge to
$\chi_0/\beta$ and $J_0$, respectively. Their corrections are exponentially
small at fixed $H$, and the remaining terms are bounded by
$O(e^{-\beta\Delta})$ for $\Kmetric$ and
$O(\beta^2e^{-\beta\Delta})$ for the SLD form. This proves
Eq.~\eqref{eq-lambda-scaling}, with convergence also in matrix norm on the
fixed finite-dimensional space.

For a frozen direction, write $b_i=O_{ii}-O_{00}$, so $b_0=0$.
The diagonal covariance satisfies
\begin{equation}
 p_0\sum_{i>0}p_i|b_i|^2
 \le\operatorname{Var}_p(O_{ii})
 \le\sum_{i>0}p_i|b_i|^2.
 \label{eq-diagonal-variance-envelope}
\end{equation}
Indeed, the squared mean subtracted from the upper expression is at most
$(1-p_0)\sum_{i>0}p_i|b_i|^2$ by Cauchy-Schwarz.
A pair with $0<E_i<E_j$ contributes
\begin{equation}
 \frac{2e^{-\beta E_i}(1-e^{-\beta(E_j-E_i)})}
 {Z\beta(E_j-E_i)}|O_{ij}|^2
 \label{eq-excited-pair-weight}
\end{equation}
to $\Kmetric[O,O]$. Equal-energy pairs instead contribute
$2e^{-\beta E_i}|O_{ij}|^2/Z$.
There are finitely many energies and $1\le Z\le d$. Consequently all channels
in $Q_{\Delta_\star}$ have weights at least a positive constant times
$\beta^{-1}e^{-\beta\Delta_\star}$ for $\beta$ above a fixed positive scale.
Equations~\eqref{eq-diagonal-variance-envelope} and
\eqref{eq-excited-pair-weight} therefore imply, for every frozen $O$,
\begin{equation}
 \Kmetric_\beta[O,O]\ge
 a\beta^{-1}e^{-\beta\Delta_\star}Q_{\Delta_\star}(O)
 \ge a'\beta^{-1}e^{-\beta\Delta_\star}\|O\|^2.
 \label{eq-frozen-form-lower}
\end{equation}
Conversely, choose a unit frozen $O_\star$ with response gap $\Delta_\star$.
All its response channels have activation energy at least $\Delta_\star$,
so $\Kmetric[O_\star,O_\star]\le C e^{-\beta\Delta_\star}$.
The same argument for one fixed $O$ gives its directional KM envelopes in
Eq.~\eqref{eq-frozen-direction-envelopes}.

It remains to control mixing between active and frozen directions, rather than only individual
basis elements. On $\mathcal A_R\oplus\mathcal F_R$, split off the
ground-to-excited pairs to write
\begin{equation}
 \Kmetric_R=
 \begin{pmatrix}G_\beta&0\\0&0\end{pmatrix}
 +\begin{pmatrix}B_\beta&S^\top\\S&C_\beta\end{pmatrix},
 \qquad
 \begin{pmatrix}B_\beta&S^\top\\S&C_\beta\end{pmatrix}\succeq0.
 \label{eq-response-positive-split}
\end{equation}
The second matrix is a positive form consisting of the diagonal covariance
and pairs of excited states. When $\mathcal A_R\ne\{0\}$,
$\beta G_\beta\to\chi_0|_{\mathcal A_R}\succ0$, whereas
$\|B_\beta\|=O(e^{-\beta\Delta})$. Hence
$B_\beta\preceq G_\beta/2$ for sufficiently large $\beta$.
Positivity of the residual form gives
$|x^\top S^\top y|\le
\sqrt{x^\top B_\beta x}\sqrt{y^\top C_\beta y}$.
Using $2\sqrt{uv}\le2u+v/2$ yields
\begin{equation}
 \Kmetric_R\succeq\tfrac12
 \begin{pmatrix}G_\beta&0\\0&C_\beta\end{pmatrix}.
 \label{eq-response-mixing-bound}
\end{equation}
This bounds all linear combinations. Together with
Eq.~\eqref{eq-frozen-form-lower} and the test direction $O_\star$, it proves
Eq.~\eqref{eq-mu-scaling}. If the active subspace is empty, there is no mixing.
If the frozen subspace is empty, matrix convergence to $\chi_0/\beta$ gives
the first conclusion of Eq.~\eqref{eq-active-block-scaling}.

For SLD, let $W=E_{d-1}-E_0$ be the fixed spectral width.
Lemma~2 and $1\le x\coth x\le1+x$ for $x\ge0$, with the value at zero taken
by continuity, give the matrix inequalities
\begin{equation}
 \frac{\beta^2}{1+\beta W/2}\Kmetric_R
 \preceq F^{\mathrm{SLD}}_R\preceq\beta^2\Kmetric_R.
 \label{eq-finite-width-comparison}
\end{equation}
The left factor is bounded below by a positive constant times $\beta$ at
large $\beta$. Applying this comparison to the KM lower bound and testing
$O_\star$ for the upper bound proves Eq.~\eqref{eq-fsld-block}, and similarly
the directional SLD envelopes. When no frozen direction exists,
$F^{\mathrm{SLD}}_R\to J_0|_{V_R}\succ0$ proves the remaining active-only
conclusion. \hfill$\square$

\textit{Polynomial factors and uniformity.}
Two three-level examples explain the envelopes. Take
$H=\operatorname{diag}(0,\Delta_1,\Delta_2)$ with
$0<\Delta_1<\Delta_2$. The frozen operator
$O=|1\rangle\langle2|+|2\rangle\langle1|$ has
\begin{align}
 \Kmetric[O,O]&\sim
 \frac{2e^{-\beta\Delta_1}}{\beta(\Delta_2-\Delta_1)},\notag\\
 F^{\mathrm{SLD}}[O,O]&\sim
 \frac{4e^{-\beta\Delta_1}}{(\Delta_2-\Delta_1)^2}.
 \label{eq-three-level-offdiagonal}
\end{align}
In contrast, for the diagonal family
$O_t=(t|1\rangle\langle1|+|2\rangle\langle2|)/\sqrt{1+t^2}$,
\begin{equation}
 \Kmetric[O_t,O_t]=
 \frac{t^2e^{-\beta\Delta_1}+e^{-\beta\Delta_2}}{1+t^2}
 [1+o(1)]
 \label{eq-three-level-diagonal}
\end{equation}
as $\beta\to\infty$ for each fixed $t\ge0$.
For every $t>0$ the response gap is $\Delta_1$, but its leading coefficient
tends to zero as $t\to0$. At $t=0$ the response gap is $\Delta_2$.
An overall constant rescaling implements the normalized Hilbert-Schmidt
convention without changing either conclusion. A uniform positive prefactor
at every direction's own response gap is therefore unavailable, even in
fixed dimension. The cumulative form at $\Delta_\star$ avoids this problem.

For a fixed frozen direction, a leading diagonal or equal-energy channel
gives $\Kmetric\sim a e^{-\beta\Delta_O^{\mathrm{exc}}}$ and
$F^{\mathrm{SLD}}\sim a\beta^2e^{-\beta\Delta_O^{\mathrm{exc}}}$.
If all leading channels connect distinct excited energies, the powers instead
are $\beta^{-1}$ and $\beta^0$, as in
Eq.~\eqref{eq-three-level-offdiagonal}. Thus inverse-information costs must
retain the indicated polynomial factors.

Theorem~1 takes $\beta\to\infty$ after fixing $H$ and $V_R$.
A size-uniform extension would additionally require control of the
cumulative and active response forms and thermal remainders. Finiteness,
a gap, and clustering alone do not supply this control. The ground-state population
can vanish with volume at fixed temperature, and a finite-size splitting
can close while the bulk gap stays open. Critical and degenerate-ground-space
limits require a separate analysis.

\begin{figure*}
\centering
\includegraphics[width=0.92\textwidth]{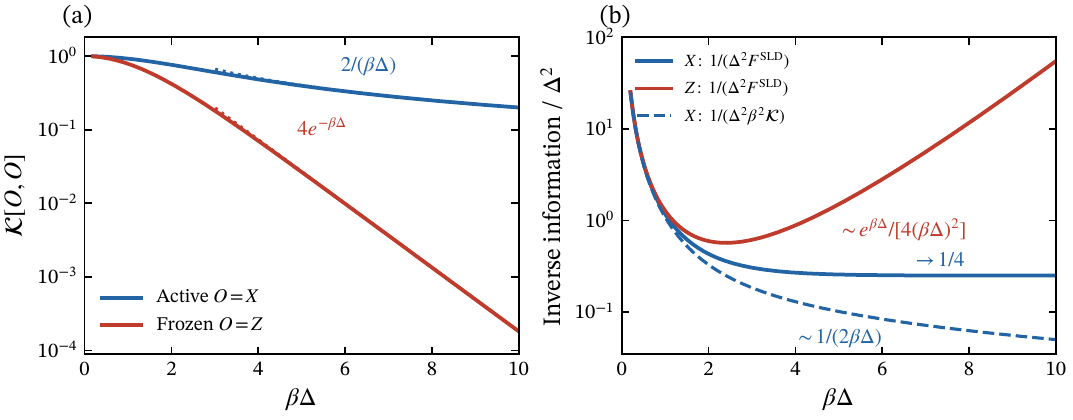}
\caption{Directional responses for $H=(\Delta/2)Z$. (a) The Kubo-Mori
covariances of the active perturbation $X$ and the frozen perturbation $Z$.
Dotted curves are $2/(\beta\Delta)$ and $4e^{-\beta\Delta}$, respectively.
(b) The pointwise
inverse-SLD information, divided by $\Delta^2$, for these two directions,
and the active inverse-KM information $1/(\beta^2\Kmetric[X,X]\Delta^2)$
(dashed). The inverse informations set local asymptotic one-parameter costs.
Finite-accuracy lower bounds use the segment information in
Theorem~2. The frozen inverse-SLD curve grows as
$e^{\beta\Delta}/(\beta\Delta)^2$, including its polynomial factor.}
\label{fig-dichotomy}
\end{figure*}

\textit{Qubit illustration.}
For $H=(\Delta/2)Z$, the perturbations $X$ and $Z$ are respectively active
and frozen. Their exact directional metrics are
\begin{align}
 \Kmetric[X,X]&=\frac{2\tanh(\beta\Delta/2)}{\beta\Delta},\notag\\
 \Kmetric[Z,Z]&=\operatorname{sech}^2(\beta\Delta/2),\notag\\
 F^{\mathrm{SLD}}[X,X]&=\frac{4\tanh^2(\beta\Delta/2)}{\Delta^2},\notag\\
 F^{\mathrm{SLD}}[Z,Z]&=\beta^2\operatorname{sech}^2(\beta\Delta/2).
 \label{eq-qubit-directional-metrics}
\end{align}
At low temperature, $\Kmetric[X,X]\sim2/(\beta\Delta)$ and
$F^{\mathrm{SLD}}[X,X]\to4/\Delta^2$, whereas
$\Kmetric[Z,Z]\sim4e^{-\beta\Delta}$ and
$F^{\mathrm{SLD}}[Z,Z]\sim4\beta^2e^{-\beta\Delta}$.
The pointwise inverse informations are consequently
$1/F^{\mathrm{SLD}}[X,X]\to\Delta^2/4$ and
$1/F^{\mathrm{SLD}}[Z,Z]\sim e^{\beta\Delta}/(4\beta^2)$.
For the two-dimensional candidate space $\mathrm{span}\{X,Z\}$ the cross
terms vanish, and the frozen entry determines both smallest eigenvalues at
low temperature. Figure~\ref{fig-dichotomy} illustrates these formulas.

\begin{figure}[tbp]
\centering
\includegraphics[width=\linewidth]{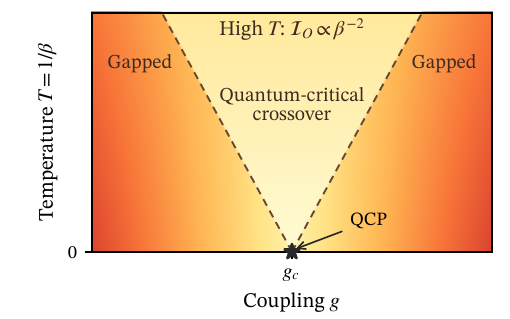}
\caption{Schematic temperature-coupling landscape. At the same gapped
instance, the inverse SLD information $\mathcal I_O=1/F^{\mathrm{SLD}}[O,O]$
can approach $1/J_0(O)$ for an active direction and grow as
$e^{\beta\Delta_O^{\mathrm{exc}}}/\beta^2$ for a conserved frozen direction.
Dashed lines sketch a quantum-critical crossover.}
\label{fig-landscape}
\end{figure}

\textit{Qualitative landscape.}
Figure~\ref{fig-landscape} places the directional responses alongside a
schematic thermodynamic quantum-critical crossover~\cite{sachdev2011quantum}.
Active and frozen directions may coexist at the same gapped instance.
Ground-state fidelity can respond strongly to
criticality~\cite{zanardi2006ground,gu2010fidelity}. Information scaling
inside the fan requires an analysis beyond the fixed-system limit of
Theorem~1.

\section{Instance-dependent lower bound}\label{sec-lower}
We now distinguish a finite-separation testing bound from its pointwise local limit. Fix $\beta>0$. All intermediate coupling vectors considered below belong to the admissible model. Success at the two specified endpoints is sufficient for the testing reduction. A guarantee uniform over the full model implies this two-endpoint guarantee.

\emph{Lemma 3} (Relative entropy and the metric).
For $f(\lambda)=\log Z(\lambda)$ and $\rho_\lambda=\rho_\beta(\lambda)$,
\begin{equation}
 D(\rho_\lambda\|\rho_{\lambda+\delta})
 =\beta^2\int_0^1(1-t)\delta^\top\Kmetric(\lambda+t\delta)\delta\,dt.
 \label{eq-relent}
\end{equation}
In particular,
\begin{equation}
 D(\rho_\lambda\|\rho_{\lambda+\delta})
 \le\frac{\beta^2}{2}\max_{0\le t\le1}
 \delta^\top\Kmetric(\lambda+t\delta)\delta.
 \label{eq-relent-bound}
\end{equation}
\noindent\emph{Proof.}
The identity $\log\rho_\lambda=-\beta H(\lambda)-f(\lambda)$ gives the Bregman divergence
$D=f(\lambda+\delta)-f(\lambda)-\delta^\top\nabla f(\lambda)$. The integral Taylor remainder and Eq.~\eqref{eq-grad-hess} give Eq.~\eqref{eq-relent}.\hfill$\square$

\emph{Proposition 2} (Finite-segment Kubo-Mori bound).
Let $v$ be a unit coefficient vector supported in $R$, and suppose the segment $\lambda+tv$, $0\le t\le2\eps$, is admissible. Define
\begin{equation}
 \bar\mu_{v,2\eps}=\max_{0\le t\le2\eps}
 v^\top\Kmetric_R(\lambda+tv)v.
 \label{eq-mubar}
\end{equation}
Any estimator of $v^\top\lambda$ with error strictly below $\eps$ and success probability at least $2/3$ at both endpoints obeys
\begin{equation}
 N\ge\frac{1}{9\beta^2\eps^2\bar\mu_{v,2\eps}}.
 \label{eq-km-lower}
\end{equation}
\noindent\emph{Proof.}
The midpoint decision rule converts the estimator into a binary test with success at least $2/3$ under equal priors. Thus the normalized trace distance $T_N=\tfrac12\|\rho_\lambda^{\otimes N}-\rho_{\lambda+2\eps v}^{\otimes N}\|_1$ is at least $1/3$. Quantum Pinsker, with natural logarithms, and additivity imply $T_N^2\le ND/2$. Lemma~3 bounds the one-copy relative entropy by $2\beta^2\eps^2\bar\mu_{v,2\eps}$, proving the result.\hfill$\square$

\emph{Lemma 4} (Fidelity and pathwise SLD information).
Use the root fidelity
$f(\rho,\sigma)=\Tr\sqrt{\sqrt\rho\sigma\sqrt\rho}$ and Bures distance $D_B^2=2(1-f)$. For a straight parameter segment,
\begin{equation}
 D_B(\rho_\lambda,\rho_{\lambda+\delta})
 \le\frac12\int_0^1\sqrt{\delta^\top F^{\mathrm{SLD}}(\lambda+t\delta)\delta}\,dt.
 \label{eq-bures-path}
\end{equation}
Consequently,
\begin{equation}
 1-f(\rho_\lambda,\rho_{\lambda+\delta})
 \le\frac18\max_{0\le t\le1}
 \delta^\top F^{\mathrm{SLD}}(\lambda+t\delta)\delta.
 \label{eq-infidelity}
\end{equation}
\noindent\emph{Proof.}
The infinitesimal Bures metric equals one quarter of the SLD information~\cite{braunstein1994statistical,hubner1992computation}. The distance between the endpoints is no greater than the length of this path, giving Eq.~\eqref{eq-bures-path}. Squaring and using $D_B^2=2(1-f)$ proves Eq.~\eqref{eq-infidelity}.\hfill$\square$

\emph{Theorem 2} (Finite-segment SLD lower bound).
Under the same endpoint and estimation conditions as Proposition~2, set
\begin{equation}
 \bar F_{v,2\eps}=\max_{0\le t\le2\eps}
 v^\top F^{\mathrm{SLD}}_R(\lambda+tv)v.
 \label{eq-fbar}
\end{equation}
Then, without an unbiasedness assumption,
\begin{equation}
 N\ge\frac{1}{9\eps^2\bar F_{v,2\eps}}.
 \label{eq-lower}
\end{equation}
This bound holds at finite separation, and is at least as strong as Eq.~\eqref{eq-km-lower} for the same segment.

\noindent\emph{Proof.}
Let $f=f(\rho_\lambda,\rho_{\lambda+2\eps v})$. Lemma~4 gives $1-f\le\eps^2\bar F_{v,2\eps}/2$. Fidelity is multiplicative, and the Fuchs-van de Graaf inequality gives $T_N^2\le1-f^{2N}$~\cite{fuchs1999cryptographic,jozsa1994fidelity}. The successful test has $T_N\ge1/3$, as above. Since $0\le f\le1$,
\begin{equation}
 \frac19\le T_N^2\le1-f^{2N}
 \le2N(1-f)\le N\eps^2\bar F_{v,2\eps}.
 \label{eq-testing-chain}
\end{equation}
This proves Eq.~\eqref{eq-lower} with no Taylor approximation or small-infidelity condition. Finally, Lemma~2 implies $\bar F_{v,2\eps}\le\beta^2\bar\mu_{v,2\eps}$.\hfill$\square$

The strict error convention removes the midpoint tie for endpoints separated by exactly $2\eps$. For error at most $\eps$, one can instead choose separation $(2+\eta)\eps$ with any fixed $\eta>0$ and modify the constant and segment accordingly. If the right-hand side of Eq.~\eqref{eq-lower} is less than one, the inequality is simply weak. A zero segment information would imply identical endpoint states and make the assumed successful test impossible.

\emph{Corollary 1} (Coordinates and local limits).
For $v=e_a$, define $\bar F_{a,2\eps}=\max_{0\le t\le2\eps}F^{\mathrm{SLD}}_{aa}(\lambda+te_a)$. Estimating $\lambda_a$ at both endpoints requires
\begin{equation}
 N\ge\frac{1}{9\eps^2\bar F_{a,2\eps}}.
 \label{eq-coordinate-bound}
\end{equation}
For a general unit $v$, a simultaneous coordinate-wise estimator with maximum error strictly below $\delta$ yields a scalar error below $\|v\|_1\delta$. Suppose this simultaneous accuracy holds with probability at least $2/3$ at both endpoints of the segment $\lambda+tv$, $0\le t\le2\|v\|_1\delta$, and that this segment is admissible. Then
\begin{equation}
 N\ge\frac{1}{9\|v\|_1^2\delta^2
 \bar F_{v,2\|v\|_1\delta}}.
 \label{eq-coordinate-transfer}
\end{equation}
For $s$ supported terms, $\|v\|_1^2\le s$. This is a lower bound for simultaneous recovery. It does not identify an arbitrary preselected coordinate as the hard one.

At fixed finite system size, fixed $\beta$, and a fixed interior point, continuity gives
\begin{equation}
 \bar F_{v,2\eps}\longrightarrow v^\top F^{\mathrm{SLD}}_R(\lambda)v
 \quad(\eps\to0).
 \label{eq-pointwise-limit}
\end{equation}
If $v$ is a minimal eigenvector at $\lambda$, Eq.~\eqref{eq-lower} therefore gives the inverse-minimum-eigenvalue scale in this local limit. At finite $\eps$, that replacement is justified, for example, by an explicitly verified bound
\begin{equation}
 \bar F_{v,2\eps}\le C\,v^\top F^{\mathrm{SLD}}_R(\lambda)v.
 \label{eq-segment-comparability}
\end{equation}
The dependence of $C$ on temperature and size must then be retained.\hfill$\square$

One sufficient condition for Eq.~\eqref{eq-segment-comparability} is $|\partial_t\log F_v(t)|\le L$ on the segment, where $F_v(t)=v^\top F^{\mathrm{SLD}}(\lambda+tv)v>0$. It gives $C=e^{2\eps L}$. Continuity at each fixed $\beta$ alone does not bound this constant uniformly as $\beta\to\infty$.

Theorem~1 characterizes the \emph{pointwise} information as temperature decreases at fixed Hamiltonian. Its inverse-information scales translate into a finite-error lower bound only with segment control such as Eq.~\eqref{eq-segment-comparability}. Alternatively, one first takes the local estimation limit at each fixed temperature. In that sense an active direction has a limiting information scale $J_0(O)>0$. For a commuting frozen direction with activation gap $\Delta_O^{\mathrm{exc}}$, the leading information is proportional to $\beta^2e^{-\beta\Delta_O^{\mathrm{exc}}}$, and its inverse scale includes the factor $\beta^{-2}$.

\emph{Corollary 2} (Finite-error bound along a frozen direction).
At a fixed finite Hamiltonian with a unique ground state, let $O=O_v$
be a nonzero frozen direction with $\|v\|_2=1$. Set
\begin{equation}
 B=O-O_{00}I,\qquad b=\|B\|_{\mathrm{op}}>0,\qquad
 \Delta_f=\Delta_O^{\mathrm{exc}}.
 \label{eq-frozen-segment-definitions}
\end{equation}
Let $r$ be the dimension of the sum of all eigenspaces of $H$ with
excitation energy at least $\Delta_f$. If the segment $H+tO$,
$0\le t\le2\eps$, is admissible and $2\eps b<\Delta_f$, then
\begin{equation}
 \bar F_{v,2\eps}\le r b^2\beta^2
 e^{-\beta(\Delta_f-2\eps b)}.
 \label{eq-frozen-segment-upper}
\end{equation}
Under the endpoint estimation conditions of Theorem~2,
\begin{equation}
 N\ge
 \frac{e^{\beta(\Delta_f-2\eps b)}}{9\eps^2r b^2\beta^2}.
 \label{eq-frozen-finite-error}
\end{equation}

\noindent\emph{Proof.}
By Eq.~\eqref{eq-response-gap} and the frozen condition, $B$ annihilates
every eigenspace below $\Delta_f$, including the ground state.
Hermiticity removes the reverse couplings as well. The complementary
$r$-dimensional sector is therefore invariant under
$H-E_0I+tB$, with energies at least $\Delta_f-tb$ by the operator-norm
bound. On the full segment its lowest energy is at least
$\Delta_f-2\eps b>0$. The ground state remains at zero after subtracting
the scalar shift, so the partition function is at least one and this
sector's thermal population is at most
$r e^{-\beta(\Delta_f-2\eps b)}$.
The logarithmic mean is no greater than the arithmetic mean, giving
$\Kmetric_t[O,O]\le\operatorname{Var}_{\rho_t}(O)$ in the Lehmann sum.
Together with Lemma~2 and $B^2\preceq b^2P_{[\Delta_f,\infty)}$, this yields
\begin{align}
 F_t^{\mathrm{SLD}}[O,O]
 &\le\beta^2\Kmetric_t[O,O]
 \le\beta^2\operatorname{Var}_{\rho_t}(B)\notag\\
 &\le\beta^2\operatorname{Tr}(\rho_tB^2)
 \le r b^2\beta^2 e^{-\beta(\Delta_f-2\eps b)}.
\end{align}
Maximizing over $t$ proves Eq.~\eqref{eq-frozen-segment-upper}. Theorem~2
then proves Eq.~\eqref{eq-frozen-finite-error}.\hfill$\square$

This is a fixed-nonzero-error consequence for both commuting and
noncommuting frozen directions. Its conservative exponent is
$\Delta_f-2\eps b$, rather than the exact pointwise threshold
$\Delta_f$ at fixed $\eps$. The constants depend on the finite system.
No size-uniform conclusion is implied. In special cases, direct control
of the segment improves this estimate.

For instance, at $H=\lambda Z$ with $\lambda>0$,
\begin{equation}
 F^{\mathrm{SLD}}[Z,Z]=\beta^2\operatorname{sech}^2(\beta\lambda),\qquad
 \frac{1}{F^{\mathrm{SLD}}[Z,Z]}
 \sim\frac{e^{2\beta\lambda}}{4\beta^2}.
 \label{eq-lower-frozen}
\end{equation}
For the admissible one-sided segment $\lambda+t$, $0\le t\le2\eps$, this information decreases with $t$, so its segment maximum equals the left-endpoint value. Equation~\eqref{eq-coordinate-bound} then gives a finite-error lower bound with precisely this inverse-temperature prefactor. This special monotonicity is not assumed for general directions.

\section{Numerical illustration}\label{sec-numerics}

We illustrate directional and collective information on finite spin chains.
The plotted inverse informations are pointwise local-asymptotic scales.
Finite-error conclusions use Section~\ref{sec-lower}. The collective
rank calculation tests the mechanism of Theorem~1 at a fixed instance.

\subsection{Finite-size splitting and charge response in the XXZ chain}

We use Pauli matrices and periodic boundary conditions in
\begin{equation}
 H=\sum_{i=0}^{n-1}\left(X_iX_{i+1}+Y_iY_{i+1}
                   +1.5Z_iZ_{i+1}\right),\qquad i+n\equiv i.
 \label{eq-xxz-numerical}
\end{equation}
The two tested perturbations are explicitly
\begin{equation}
 O_{\mathrm{xy}}=\frac{X_0X_1+Y_0Y_1}{\sqrt2},\qquad
 Q=\frac{1}{\sqrt n}\sum_{i=0}^{n-1}Z_i.
 \label{eq-numerical-directions}
\end{equation}
They have unit normalized Hilbert-Schmidt norm,
$2^{-n}\Tr(O^2)=1$, equivalently unit coefficient norm in the orthonormal
Pauli basis. This normalization does not mean unit spectral operator norm, since
$\|O_{\mathrm{xy}}\|_{\mathrm{op}}=\sqrt2$ and
$\|Q\|_{\mathrm{op}}=\sqrt n$. The first direction is supported on one
bond and has nonzero ground-state response. The second is a collective
direction with $[Q,H]=0$, and its response comes from the thermal occupation
of sectors with different magnetization.

Three distinct gaps must be kept separate. The finite-size level splitting
is $\delta_n=E_1(n)-E_0(n)$. The thermodynamic bulk gap
$\Delta_{\mathrm{bulk}}$ is the gap above the complete ground-state
manifold, which is twofold in the infinite antiferromagnetic XXZ chain at
this anisotropy~\cite{dugave2015xxz,dugave2015form}. The operator-dependent gap
$\Delta_Q^{\mathrm{exc}}(n)$ is the lowest excitation energy with a
magnetization different from the ground state's. At $n=10$, diagonalizing
all magnetization sectors gives
\begin{equation}
 \delta_{10}=1.142569\ldots,\qquad
 \Delta_Q^{\mathrm{exc}}(10)=2.529635\ldots.
 \label{eq-xxz-gaps}
\end{equation}
The first excited state has the same zero magnetization as the ground
state. It therefore gives no charge contrast. The lowest responding
states are the doublet with $\sum_iZ_i=\pm2$.

\begin{table}[tb]
\caption{Finite-size XXZ energies in the convention of
Eq.~\eqref{eq-xxz-numerical}. The first column of energies is the splitting
between the two lowest states in the zero-magnetization sector. The last
column is the lowest energy in the $\sum_iZ_i=2$ sector relative to the
ground state. Here $q$ denotes the eigenvalue of $\sum_iZ_i$, and spin inversion
gives the same value in the $-2$ sector.
All sectors were checked at $n=10$. These data do not determine a
thermodynamic bulk gap.}
\label{tab-xxz-sizes}
\begin{ruledtabular}
\begin{tabular}{rcc}
$n$ & $\delta_n$ & $E_{q=2,\min}-E_{q=0,\min}$ \\
\hline
6  & 2.119344 & 3.861335 \\
10 & 1.142569 & 2.529635 \\
14 & 0.743175 & 1.918243 \\
20 & 0.457257 & 1.438323
\end{tabular}
\end{ruledtabular}
\end{table}

Table~\ref{tab-xxz-sizes} illustrates the size dependence. Both $1.14$ and $2.53$ are finite-size values. Neither estimates
$\Delta_{\mathrm{bulk}}$. The first is the splitting toward the
quasidegenerate N\'eel pair, so the finite-chain nondegeneracy cannot
justify a size-uniform unique-ground-state hypothesis.

\begin{figure*}[tb]
\centering
\includegraphics[width=0.94\textwidth]{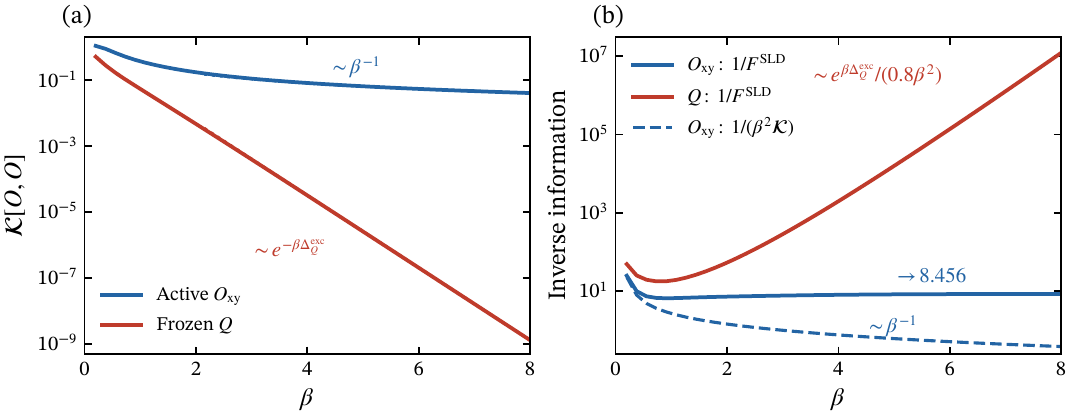}
\caption{Directional response on the ten-site periodic XXZ chain
of Eq.~\eqref{eq-xxz-numerical}. The tested operators are the local
XY bond $O_{\mathrm{xy}}=(X_0X_1+Y_0Y_1)/\sqrt2$ and the collective
charge $Q=\sum_iZ_i/\sqrt{10}$, both with unit normalized
Hilbert-Schmidt norm. The finite-size splitting is
$\delta_{10}=1.142569\ldots$, whereas the charge-response gap is
$\Delta_Q^{\mathrm{exc}}(10)=2.529635\ldots$.
(a) Kubo-Mori responses. Dotted curves, drawn for $\beta\ge2$, are the
low-temperature asymptotes $0.32588657/\beta$ and
$0.8e^{-\beta\Delta_Q^{\mathrm{exc}}}$, with prefactors determined from
the spectrum. (b) Solid curves show the pointwise inverse SLD informations.
The dashed curve shows $1/(\beta^2\Kmetric[O_{\mathrm{xy}},O_{\mathrm{xy}}])$.
These are inverse-information scales, not finite-error sample guarantees.
The frozen inverse information includes the factor $\beta^{-2}$.
The plotted scalar responses are not, in general, the full-block minimum
eigenvalues.}
\label{fig-benchmark}
\end{figure*}

Figure~\ref{fig-benchmark} is obtained from exact diagonalization of the
full ten-spin Hilbert space, implemented separately in its conserved
magnetization sectors. For the bond,
\begin{align}
 \Kmetric[O_{\mathrm{xy}},O_{\mathrm{xy}}]
     &\sim\frac{0.32588657}{\beta},\nonumber\\
 F^{\mathrm{SLD}}[O_{\mathrm{xy}},O_{\mathrm{xy}}]
     &\longrightarrow0.11825741.
 \label{eq-xxz-active-limits}
\end{align}
Thus its inverse SLD information tends to $8.45613$, while the inverse
Kubo-Mori information falls as $1/\beta$. At $\beta=8$ their ratio
$\beta^2\Kmetric/F^{\mathrm{SLD}}$ is $22.0024$. For the charge, the
two lowest responding states each have $Q^2=4/10$, giving
\begin{align}
 \Kmetric[Q,Q]&\sim0.8e^{-\beta\Delta_Q^{\mathrm{exc}}},\nonumber\\
 \frac{1}{F^{\mathrm{SLD}}[Q,Q]}
   &\sim\frac{e^{\beta\Delta_Q^{\mathrm{exc}}}}{0.8\beta^2}.
 \label{eq-xxz-charge-asymptote}
\end{align}
The fitted decay rate of $\Kmetric[Q,Q]$ on $\beta\in[2,8]$ is
$2.52143$, approaching the response gap rather than the finite-size
splitting. The equality $F^{\mathrm{SLD}}[Q,Q]=\beta^2\Kmetric[Q,Q]$
holds because $Q$ commutes with $H$.

The scalar curves should not be identified with the minimum eigenvalue of
the full block at every temperature. For example, in the 30-direction
basis specified in Appendix~\ref{app-numerics}, at $\beta=1.8$ the
minimum Kubo-Mori eigenvalue is $8.84273\times10^{-4}$, whereas
$\Kmetric[Q,Q]=7.68796\times10^{-3}$. The charge does give the smallest
Kubo-Mori and SLD eigenvalues at $\beta=8$ to numerical precision.

The collective threshold in Theorem~1 can also be checked directly in
this block. At $n=10$, the numerical kernel of the ground-state response
form is two dimensional and coincides with
$\operatorname{span}\{H/\sqrt{42.5},Q\}$. Both directions are analytically
frozen. The smallest positive eigenvalue of $J_0$ is
$1.05091\times10^{-6}$. Table~\ref{tab-xxz-collective} reports the ranks
of the cumulative response form restricted to this kernel. The first
excited state responds to the energy-scale direction but has no charge
contrast. Including the lowest charge-changing doublet resolves both
directions, giving $\Delta_\star=2.529635\ldots$ for this numerical block.
This verifies the collective mechanism at this finite instance. The
absence of additional null directions is a numerical conclusion.

\begin{table}[tb]
\caption{Cumulative response on the two-dimensional numerical frozen
subspace of the ten-site XXZ block. The eigenvalues use the
coefficient-unit orthogonal basis $H/\sqrt{42.5},Q$.
The numerical rank tolerance is $10^{-10}$. Zeros are rounded.}
\label{tab-xxz-collective}
\begin{ruledtabular}
\begin{tabular}{lcc}
Cutoff $e$ & Eigenvalues of $Q_e$ & Rank \\
\hline
$\delta_{10}/2$ & $0,\;0$ & 0 \\
$\delta_{10}$ & $0,\;0.0307168$ & 1 \\
$\Delta_Q^{\mathrm{exc}}$ & $0.331849,\;0.800000$ & 2
\end{tabular}
\end{ruledtabular}
\end{table}

\subsection{A strictly local frozen direction}

\begin{figure*}[tb]
\centering
\includegraphics[width=0.94\textwidth]{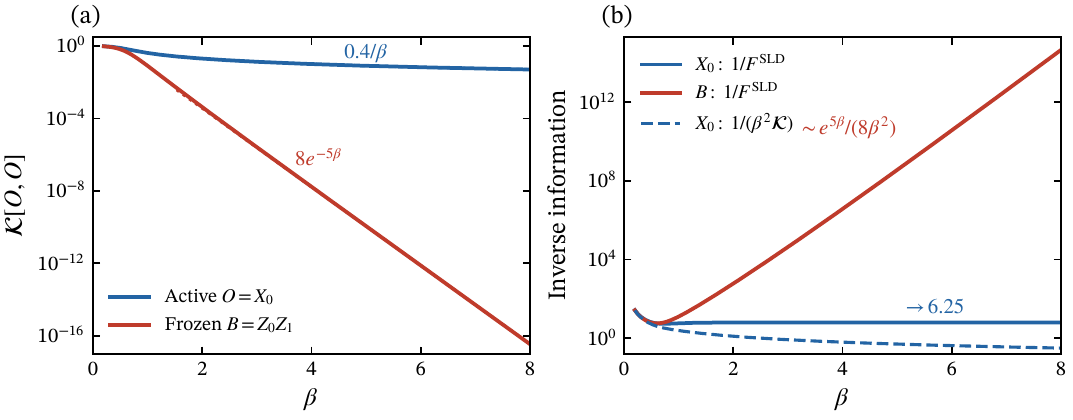}
\caption{Strictly local active and frozen directions in the ten-site
classical Ising chain with longitudinal field $1/2$,
Eq.~\eqref{eq-classical-ising}. The unique ground state has gap $5$.
(a) Kubo-Mori responses of $X_0$ and the conserved bond $B=Z_0Z_1$.
Dotted curves for $\beta\ge1.5$ are the exact leading asymptotes
$0.4/\beta$ and $8e^{-5\beta}$.
(b) Pointwise inverse SLD informations (solid) and the inverse
Kubo-Mori information of $X_0$ (dashed). The active inverse SLD
information tends to $25/4=6.25$, while the frozen value grows as
$e^{5\beta}/(8\beta^2)$. Both operators are supported on at most two
sites.}
\label{fig-local-frozen}
\end{figure*}

A separate model provides a unique ground state and a frozen direction
supported on a bounded region. Its Hamiltonian is
\begin{equation}
 H_0=-\sum_{i=0}^{9}Z_iZ_{i+1}-\frac12\sum_{i=0}^{9}Z_i,
 \label{eq-classical-ising}
\end{equation}
again with periodic boundary conditions. The ground state is the all-up
configuration, and a single spin flip costs $\Delta=5$. We compare the
unit-norm Pauli operators $X_0$ and $B=Z_0Z_1$. The transverse direction
$X_0$ connects the ground state to one spin-flip excitation, so
\begin{equation}
 \Kmetric[X_0,X_0]\sim\frac{2}{5\beta},\qquad
 F^{\mathrm{SLD}}[X_0,X_0]\longrightarrow\frac4{25}.
 \label{eq-ising-active-limits}
\end{equation}
The bond commutes with $H_0$. Either of the two single-spin flips at its
endpoints changes its eigenvalue from $+1$ to $-1$. Consequently,
\begin{equation}
 \Kmetric[B,B]\sim8e^{-5\beta},\qquad
 \frac1{F^{\mathrm{SLD}}[B,B]}\sim\frac{e^{5\beta}}{8\beta^2}.
 \label{eq-ising-frozen-limits}
\end{equation}
Figure~\ref{fig-local-frozen} shows these two local directions. Their
supports fit in a fixed two-site region, unlike the collective charge
in the XXZ example.

\subsection{A weakly active bond and its thermal crossover}

To test the effect of breaking exact conservation, we add a transverse
field,
\begin{equation}
 H_g=H_0+g\sum_iX_i,
 \label{eq-perturbed-ising}
\end{equation}
and retain the tested bond $B=Z_0Z_1$. For $g\ne0$, $[B,H_g]\ne0$,
and the bond has a nonzero ground-state response. It is weakly active,
rather than exactly frozen. Its ground-to-excited matrix elements start
at order $g$, and their squared weights start at order $g^2$. Ordinary
finite-system perturbation theory gives
\begin{align}
 \chi_B^{(0)}&=\frac{16g^2}{5^3}+O(g^4),\nonumber\\
 F^{\mathrm{SLD}}_0[B,B]&=\frac{32g^2}{5^4}+O(g^4),
 \label{eq-weakly-active-limits}
\end{align}
where the subscript $0$ denotes the zero-temperature limit. The two
single-spin flips at the endpoints of the bond supply these leading
terms.

\begin{figure*}[tb]
\centering
\includegraphics[width=0.94\textwidth]{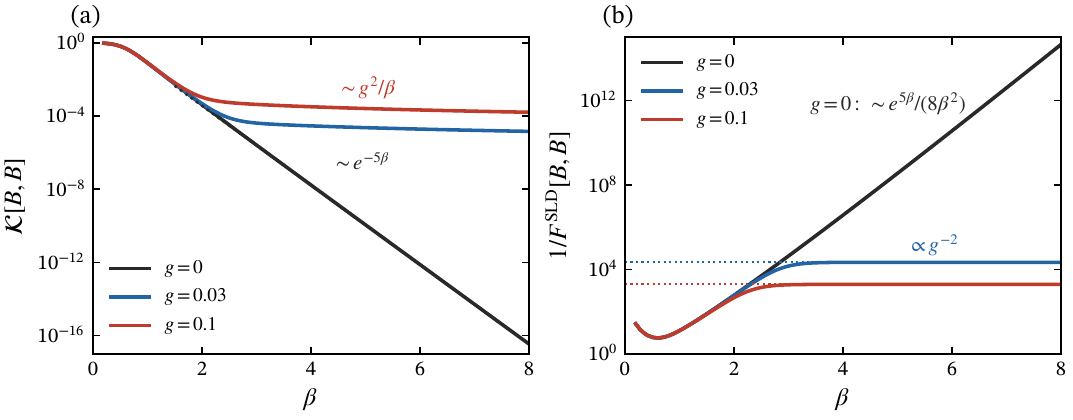}
\caption{Thermal crossover of the local bond $B=Z_0Z_1$ under the
transverse perturbation in Eq.~\eqref{eq-perturbed-ising}, on ten
periodic sites. (a) The Kubo-Mori response is exponentially suppressed
at $g=0$. For $g=0.03,0.1$ the low-temperature response instead scales
as $\chi_B^{(0)}/\beta$, with $\chi_B^{(0)}=O(g^2)$.
Dotted curves show $8e^{-5\beta}$ for $g=0$ and the independently
computed ground-state asymptotes $\chi_B^{(0)}/\beta$ for $g>0$.
(b) The pointwise inverse SLD information grows as
$e^{5\beta}/(8\beta^2)$ at $g=0$ and approaches the finite values
$1/F^{\mathrm{SLD}}_0[B,B]$ for $g>0$, indicated by horizontal dotted
lines. The perturbed bond is weakly active, not an exactly frozen
noncommuting direction.}
\label{fig-locked}
\end{figure*}

Figure~\ref{fig-locked} compares $g=0,0.03,0.1$. The perturbed response
initially follows the thermally suppressed response of the conserved
bond, before its ground-state channel dominates. At low temperature,
the Kubo-Mori response continues to decrease as
$\chi_B^{(0)}/\beta$. It does not plateau. The inverse SLD information
instead tends to a constant proportional to $g^{-2}$. Direct spectral
sums give the limiting values $2.17016\times10^4$ for $g=0.03$ and
$1.95331\times10^3$ for $g=0.1$. Their ratio, $11.1101$, is close to
$(0.1/0.03)^2$. The crossover is a competition between the thermal
contribution, approximately $8\beta^2e^{-5\beta}$, and the small
ground-state SLD response. It is not a change in whether the direction
is mathematically frozen, nor a proof of a universal crossover scale.

\section{Discussion}\label{sec-discussion}
The spectral distinction established here concerns a fixed identifiable space of Hamiltonian perturbations. An active direction changes the ground-state vector and retains positive limiting SLD information. A frozen direction acts as a scalar on the unique ground state. Its finite-temperature information is carried by responding excited states. The cumulative response form of Theorem~1 determines the largest activation threshold achievable by frozen combinations, including cancellations of lower-energy channels. Its positive minimum bounds all normalized frozen combinations in the candidate space.

The two statistical roles of temperature should be kept separate. Theorem~1 takes $\beta\to\infty$ at a fixed Hamiltonian and describes pointwise information. Theorem~2 is a finite-separation statement scored by information over an admissible parameter segment. Corollary~2 connects them at fixed nonzero error when the norm of the segment perturbation is smaller than the frozen response gap, yielding Eq.~\eqref{eq-frozen-finite-error}. Outside this condition, explicit segment control or a specified order of limits remains necessary. A lower bound for an active direction need not grow exponentially at low temperature, but this does not prove that a learner for all couplings achieves a constant-in-temperature cost. With a freely variable overall scale, the full linear Hamiltonian model necessarily contains the frozen direction proportional to $H$. A restricted active block therefore does not establish constant-in-temperature information for the full model.

The SLD and Kubo-Mori matrices, their ordering, and the multiparameter Cram\'er-Rao framework are established results~\cite{garciapintos2024estimation,patelwilde2025natural,petz1996monotone}. The zero-temperature covariance kernel already characterizes Hamiltonians sharing an eigenstate~\cite{qi2019determining}. The spectral response analysis identifies how thermal excitations resolve this kernel and sets the activation scale of its least informative combination. The fidelity bound applies this structure to a two-point estimation task without unbiasedness. The local support of a perturbation provides a restriction of the parameter model, not a claim of local measurement attainability. Existing learning algorithms~\cite{anshu2021sample,haah2024learning,bakshi2024learning,narayanan2024improved,chen2025learning} address complementary sample and computational questions.

The XXZ calculations illustrate why the three gaps must remain distinct. The first finite-size splitting belongs to a pair that becomes the thermodynamic ground-state manifold, while the displayed conserved charge responds first in a different magnetization sector. The finite-size data support the operator-dependent mechanism. They neither establish a thermodynamic response gap nor verify hypotheses uniform in system size. The longitudinal-field Ising example supplies a strictly local frozen direction, and its weakly perturbed version illustrates the crossover to a small but nonzero active response.

Spatial locality offers a separate route toward stronger results. Lieb-Robinson bounds~\cite{lieb1972finite} and ground-state exponential clustering under a gap~\cite{hastings2006spectral} control propagation and correlations, while locality-of-temperature results control distant thermal perturbations in their stated temperature regime~\cite{kliesch2014locality}. Thermal area laws and tensor-network approximations~\cite{kuwahara2021improved}, and preparation results under correlation-decay and approximate-Markov assumptions~\cite{brandao2019finite}, address further aspects of this structure. None of these properties alone supplies the uniform lower spectral bound on the response forms needed here. A related caution applies to inverse matrices. Even for band matrices, inverse-decay estimates depend on spectral conditioning~\cite{demko1984decay}. Applying such estimates to an information matrix would require additional hypotheses.

Several extensions remain open. Size-uniform results require control of
response forms and thermal remainders. Degenerate ground spaces require
a formulation in terms of the entire space. Near criticality, closing
gaps and growing correlation lengths can change locality and
response~\cite{sachdev2011quantum}. Achievable finite-sample rates for
simultaneous estimation with restricted measurements require a separate
algorithmic and compatibility analysis.

\section{Acknowledgemnts}
The author is grateful to  A. Qaiumzadeh  for helpful discussions. This work was supported by the Research Council of Norway through
its Centers of Excellence funding scheme, Project No. 353919 and Project No. 361800 “QTransMag.” We used ChatGPT and Codex (OpenAI) to help improve the clarity of the manuscript. 

\section{Data Availability} 
The data supporting this study are available from the authors upon reasonable request.

\appendix
\section{Numerical details}\label{app-numerics}

All spin matrices use the Pauli convention, and all energies in thermal
weights are shifted by the ground-state energy. The XXZ chain is built
in the computational basis. An unlike nearest-neighbor spin pair has
exchange matrix element $2$, and its diagonal Ising energy is
$1.5Z_iZ_{i+1}$. For the finite-size table we compute the four lowest
energies in the zero-magnetization sector and the two lowest in the
$\sum_iZ_i=2$ sector by sparse diagonalization for
$n=6,8,10,12,14,16,18,20$. Spin inversion supplies the $-2$ spectrum.
At $n=10$ we additionally diagonalize every magnetization sector, whose
dimensions sum to $2^{10}=1024$, and sum all their thermal contributions.
Thus the thermal traces are over the full Hilbert space, not an ensemble
restricted to zero magnetization.

The 30-direction XXZ block used for the minimum-eigenvalue check is
\begin{equation}
 \left\{
 \frac{X_iX_{i+1}+Y_iY_{i+1}}{\sqrt2},\quad
 Z_iZ_{i+1},\quad Z_i
 \right\}_{i=0}^{9}.
 \label{eq-numerical-basis}
\end{equation}
These directions are orthonormal under the normalized trace inner
product. As emphasized in the main text, the hopping bond has spectral
norm $\sqrt2$. The basis is useful for a coordinate-normalized metric
comparison. It is not a basis of spectral-norm-one hopping terms.
Rescaling a direction by a constant $c$ rescales each directional
information by $c^2$ and its inverse by $c^{-2}$.

For an operator $O$ in an energy eigenbasis, we compute
$\delta O=O-\langle O\rangle$ and use the Kubo-Mori and SLD
Lehmann sums in Lemma~2. Degenerate levels use the continuous
logarithmic-mean weight. For the perturbed Ising calculations the
logarithmic mean is evaluated stably as
\begin{equation}
 \ell_{ij}
  =\max(p_i,p_j)\frac{1-e^{-x_{ij}}}{x_{ij}},\qquad
 x_{ij}=\beta|E_i-E_j|,
 \label{eq-stable-log-mean}
\end{equation}
where the ratio is one at $x_{ij}=0$. For small $x_{ij}$, the
exponential difference is evaluated without subtracting nearly equal
numbers. Diagonal variances are evaluated as centered sums, not as
the difference of two nearly equal moments.

The classical Ising model is diagonal in the computational basis, so
its 1024 energies and the matrix elements of $X_0$ and $Z_0Z_1$ are
enumerated directly. The transverse-field perturbations at $g=0.03,0.1$
are diagonalized as real symmetric $1024\times1024$ matrices. The
zero-temperature susceptibility and SLD limits are computed directly
from the ground-to-excited spectral sums, independently of the last
thermal-grid point. The resulting gaps are $4.99748452$ and
$4.97253853$, respectively. The corresponding SLD limits for the bond
are $4.60796195\times10^{-5}$ and $5.11951032\times10^{-4}$.

Independent checks recover the analytic qubit formulas. We also verify
the frozen noncommuting three-level example
$H=\operatorname{diag}(0,1,2.5)$,
$O=|1\rangle\langle2|+|2\rangle\langle1|$ without renormalizing $O$.
The numerical limits are
$\beta e^\beta\Kmetric[O,O]\to4/3$ and
$e^\beta F^{\mathrm{SLD}}[O,O]\to16/9$, exhibiting the
$\beta^{-1}$ factor in the Kubo-Mori response. The SLD values also
agree with an independent finite-difference derivative of the Gibbs
state.

\textit{Explicit finite-space validation.}
For an independent example with cancellations and noncommuting frozen
operators, take the seven-level Hamiltonian
\begin{equation}
 H=\operatorname{diag}(0,0.7,1.4,1.4,2.3,3.1,3.9),
 \label{eq-seven-level-model}
\end{equation}
with levels indexed from $0$ to $6$. Write
$S_{ij}=|i\rangle\langle j|+|j\rangle\langle i|$ and use
\begin{align}
 F_1&=|1\rangle\langle1|,\qquad F_2=S_{23}/\sqrt2,\notag\\
 F_3&=(S_{45}+S_{56})/2,\qquad
 A=\frac{0.07S_{01}+S_{45}-S_{56}}{\sqrt{4.0098}}.
 \label{eq-seven-level-dictionary}
\end{align}
These four operators are orthonormal in the unnormalized Hilbert-Schmidt
product. Multiplying them by $\sqrt7$ implements the normalized convention
without changing the ranks or exponents. Their span excludes the identity, and $F_1,F_2,F_3$ span its frozen
subspace. A dense orthogonal rotation of the three $F_i$ makes every
chosen frozen basis vector first respond at $0.7$, although cumulative
ranks are $1,2,3$ at energies $0.7,1.4,2.3$, respectively. Thus
$\Delta_\star=2.3$. The active direction has excited-sector components
that generate nonzero thermal cross terms between active and frozen directions. The rotation
is obtained by QR decomposition of a random matrix with a fixed seed.
We verify the cumulative ranks and the matrix-order inequalities in
this rotated basis.

For the XXZ chain, we construct $C^{(0)}$ and
$J_0$ on the 30-direction block and compute the kernel from a
singular-value decomposition of the ground-state SLD response features
with threshold $10^{-10}$. Its projector differs from that onto
$\operatorname{span}\{H,Q\}$ by $3.3\times10^{-14}$ in operator norm.
All magnetization sectors enter the cumulative response calculation in
Table~\ref{tab-xxz-collective}. Finally, we verify the inequalities of Corollary~2
for commuting and noncommuting five-level perturbations, both signs of
the direction, and an inert excited level below the response gap.

These finite calculations illustrate the analytic results.
They do not establish their thermodynamic extensions.

\bibliography{references}
\end{document}